\documentclass[aps,pre,showpacs,amsmath,amssymb,amsfonts,lengthcheck,twocolumn,longbibliography,superscriptaddress,14pt]{revtex4-2}
\usepackage{bm}
\usepackage{graphicx}
\usepackage{graphics}
\usepackage{amsmath}
\usepackage{amsfonts}

\usepackage{array}          
\usepackage{makecell}  
\usepackage{amssymb}
\usepackage{makeidx}
\usepackage[colorlinks=true,citecolor=blue,linkcolor=blue,linktocpage=true,pagebackref=false]{hyperref}
\hypersetup{colorlinks=true,citecolor=blue,linkcolor=blue,filecolor=blue,urlcolor=blue}
\usepackage{color,soul} 

\usepackage{orcidlink}
\usepackage{graphicx}
\usepackage{caption}
\usepackage{subcaption}
\usepackage{graphicx}
\usepackage{ragged2e} 
\usepackage{amsmath}
\usepackage{amssymb}
\usepackage{graphicx}
\usepackage{subcaption}
\usepackage{float} 
\usepackage{xcolor}
\usepackage{tikz}
\usepackage{ragged2e}
\usepackage{physics} 
\usepackage[utf8]{inputenc}

\usepackage{makecell}       

\usepackage{booktabs}       
\usepackage{multirow}       
 \usepackage{float}
\usepackage{ulem}

\newcommand{\Sv}{\mathbf{S}}
\newcommand{\Dv}{\mathbf{D}}

\makeatletter
\long\def\@makecaption#1#2{%
  \vskip\abovecaptionskip
  \begingroup
  \justifying
  \small
  \sbox\@tempboxa{#1: #2}%
  \ifdim \wd\@tempboxa >\hsize
    #1: #2\par
  \else
    \hbox to\hsize{\hfil \box\@tempboxa \hfil}%
  \fi
  \endgroup
  \vskip\belowcaptionskip
}
\makeatother

\usetikzlibrary{arrows.meta, calc, positioning, shadows.blur}

\definecolor{hot1}{RGB}{215,67,56}
\definecolor{hot2}{RGB}{140,16,16}
\definecolor{cold1}{RGB}{34,98,189}
\definecolor{cold2}{RGB}{6,44,112}
\definecolor{axisgray}{RGB}{40,40,40}

\tikzset{
  >=Latex,
  axis/.style={line width=1.2pt, draw=axisgray},
  cycle/.style={line width=1.1pt, draw=black},
  dashB/.style={draw=black!60, line width=0.9pt, dash pattern=on 2.2pt off 2.2pt},
  flowarrow/.style={-{Latex[length=4mm]}, line width=.11pt, draw=gray},
  heatarrowH/.style={-{Latex[length=3mm]}, line width=1.5pt, draw=hot1},
  heatarrowC/.style={-{Latex[length=3mm]}, line width=1.5pt, draw=cold1},
  pt/.style={circle, inner sep=1.3pt, fill=black},
 resboxH/.style={
    rounded corners=2pt, 
    blur shadow={shadow blur steps=1, shadow xshift=-.1pt, shadow yshift=-0.pt, shadow opacity=0}, 
    inner sep=3.5pt,
    left color=hot2, right color=hot1,shadow scale=0.95, draw=white!70, line width=0.5pt
},
resboxC/.style={
    rounded corners=2pt, 
blur shadow={shadow blur steps=1, shadow xshift=-.1pt, shadow yshift=-0.pt,      shadow scale=0.95, shadow opacity=0.3},
    inner sep=3.5pt,
    left color=cold2, right color=cold1, draw=white!70, line width=0.5pt
}
}

\begin{document}
 
\title{ Entropic and thermoelastic reorganization across strain-driven chirality inversion in skyrmion textures }

\author{Bastian Castorene\,\orcidlink{0009-0002-9075-5716}}
\email{bastian.castorene.c@mail.pucv.cl}
\affiliation{Departamento de Física, Universidad Técnica Federico Santa María, 2390123 Valparaíso, Chile}
\affiliation{Instituto de Física, Pontificia Universidad Católica de Valparaíso, Casilla 4950, 2373223 Valparaíso, Chile}

\author{Martin HvE Groves\,\orcidlink{0009-0000-9711-8467}}
\affiliation{Departamento de Física, Universidad Técnica Federico Santa María, 2390123 Valparaíso, Chile}
\affiliation{Instituto de Física, Pontificia Universidad Católica de Valparaíso, Casilla 4950, 2373223 Valparaíso, Chile}

\author{Francisco J. Pe\~na\,\orcidlink{0000-0002-7432-0707}}
\affiliation{Facultad de Ingenier\'ia, Universidad San Sebasti\'an, Lago Panguipulli 1390, Puerto Montt, Chile}

\author{Tom\'as A. Escalante-Varela\,\orcidlink{0009-0001-9747-3132}}
\affiliation{CONICET and Facultad de Ingenier\'\i a, Universidad de Mendoza, 5500 Mendoza, Argentina}

\author{Gonzalo dos Santos\,\orcidlink{0000-0003-2993-2963}}
\affiliation{CONICET and Facultad de Ingenier\'\i a, Universidad de Mendoza, 5500 Mendoza, Argentina}

\author{H. Diego Rosales\, \orcidlink{0000-0002-4635-0255}}
\affiliation{Instituto de F\'isica de L\'iquidos y Sistemas Biol\'ogicos (IFLYSIB), UNLP-CONICET, Facultad de Ciencias Exactas, Universidad Nacional de La Plata, 1900 La Plata, Argentina}
\affiliation{Departamento de Cs. B\'asicas, Facultad de Ingenier\'ia, Universidad Nacional de La Plata,  1900 La Plata, Argentina}

\author{F. A. G\'omez Albarrac\'in\, \orcidlink{0000-0003-3222-2647}}
\affiliation{Instituto de F\'isica de L\'iquidos y Sistemas Biol\'ogicos (IFLYSIB), UNLP-CONICET, Facultad de Ciencias Exactas, Universidad Nacional de La Plata, 1900 La Plata, Argentina}
\affiliation{Departamento de Cs. B\'asicas, Facultad de Ingenier\'ia, Universidad Nacional de La Plata, 1900 La Plata, Argentina}

\author{Eduardo Bringa\,\orcidlink{0000-0002-1403-1954}}
\affiliation{CONICET and Facultad de Ingenier\'\i a, Universidad de Mendoza, 5500 Mendoza, Argentina}

\author{Patricio Vargas\,\orcidlink{0000-0001-9235-9747}}
\affiliation{Departamento de Física, Universidad Técnica Federico Santa María, 2390123 Valparaíso, Chile}

\date{\today}

\begin{abstract}
We investigate the macroscopic thermodynamic signatures of strain-driven chirality inversion in a chiral Kagome magnet. Using spin-lattice and Monte Carlo simulations, we show that tensile strain induces a localized entropy enhancement that closely tracks the topological crossover from skyrmion to antiskyrmion and umbrella-like textures. The specific heat resolves this entropic gain into a single ridge of enhanced response that follows the crossover and shifts to higher temperatures as the tensile strain increases, indicating that it originates from strong configurational reweighting rather than trivial thermal broadening. Additionally, the free-energy curvature reveals an entropically renormalized thermoelastic stiffness, causing the mechanical hierarchy of distinct strain sectors to invert with temperature. Ultimately, our results demonstrate that bulk thermodynamics provides a highly sensitive, practical probe for emergent strain-driven thermoelasticity and topological reorganization in chiral magnetic systems.
\end{abstract}
\maketitle
\section{Introduction}

Thermodynamics provides a universal framework for characterizing complex physical systems through a reduced set of macroscopic observables derived from their collective behavior. Among these quantities, entropy plays a central role as a state function that encodes how a system reorganizes under external control parameters~\cite{WOS:000345725300064,WOS:000425761200006,WOS:000391584800001,WOS:001124863200001,WOS:000243157900053,PhysRevE.111.034118}. Variations in magnetic field, pressure, or mechanical deformation can induce measurable entropy changes, providing direct insight into the underlying microscopic mechanisms. In magnetic systems, entropy is intimately connected to the configurational landscape of spin textures and constitutes a sensitive probe of competing phases and phase transitions.

Topological magnetic textures such as skyrmions represent a particularly rich platform where geometry, chirality, and interactions reshape the magnetic energy landscape~\cite{Nagaosa2013,Fert2013}. These particle-like spin configurations emerge from the competition between exchange interactions and chiral Dzyaloshinskii--Moriya couplings, and they have been experimentally observed in a wide variety of materials~\cite{Muhlbauer2009,Yu2010,Romming2013}. Their topological counterparts, antiskyrmions, carry the opposite winding and become favorable when the Dzyaloshinskii--Moriya interaction is anisotropic~\cite{Hoffmann2017}. They were first observed in tetragonal Heusler compounds with $D_{2d}$ symmetry~\cite{Nayak2017} and later in a material with $S_4$ symmetry~\cite{Karube2021}, and in these systems skyrmions and antiskyrmions can even be converted into one another~\cite{Peng2020}. Depending on temperature and external fields, skyrmions can organize into lattices, fluids, or more disordered states, where thermal fluctuations and entropic effects play a fundamental role in their stabilization~\cite{AlbarracinSpinLiquids2024,RosalesSkyrmionFluid2023,Desplat2018,vonMalottki2019,Schick2021}. While direct real-space imaging techniques, such as magnetic microscopy, provide exquisite local details of these textures, they often become experimentally challenging and prohibitively complex for macroscopic samples or highly dense, fluctuating skyrmion systems. In contrast, macroscopic thermodynamic probes like calorimetry offer a highly feasible and direct experimental route to detect chirality-associated phase changes. In this context, skyrmion-hosting systems exhibit clear thermodynamic signatures, including anomalies in specific heat and entropy across phase boundaries~\cite{Bauer2012,Wild2017,WOS:001339377600004,WOS:000509398900352,WOS:000361159000006,WOS:001710660100002}, reflecting a delicate balance between energetic and entropic contributions to the free energy~\cite{Rozsa2016,Zivieri2019,Bottcher2018}. For antiskyrmions, the role of entropy has received much less attention, and most studies concern the lifetime of isolated textures. In Mn--Pt--Sn, the long antiskyrmion lifetime was attributed to energetic rather than entropic effects~\cite{Potkina2020}, whereas in frustrated ultrathin films the entropic contribution to nucleation and annihilation rates differs between skyrmions and antiskyrmions~\cite{Goerzen2023}. Experimentally, magnetic entropy change measurements have been used to identify the antiskyrmion phase in bulk Mn--Pt(Pd)--Sn~\cite{Jamaluddin2019}. How the equilibrium entropy of a whole ensemble of textures reorganizes across a skyrmion--antiskyrmion crossover, however, remains largely unexplored. Understanding how entropy responds to external control parameters is therefore essential for establishing thermodynamic routes to manipulate topological magnetic textures.

In this work, we investigate the thermodynamic response of chiral magnetic textures under mechanical strain, which acts as a direct and experimentally accessible control parameter by modifying interatomic distances and, consequently, the effective magnetic interactions. A uniaxial stress of a few tens of MPa is enough to create or annihilate the skyrmion crystal in MnSi~\cite{Nii2015}, and an anisotropic strain of only 0.3\% strongly deforms skyrmions and the skyrmion lattice in FeGe~\cite{Shibata2015}. Phase-field calculations further predict that the strain-induced anisotropy of the Dzyaloshinskii--Moriya interaction can drive transitions between skyrmion and antiskyrmion states in thin films~\cite{Sun2025}. Most directly related to the present work, uniaxial strain was recently shown to tune skyrmion and antiskyrmion fluids in the chiral kagome model considered here~\cite{dosSantos2026}. In our model, strain induces anisotropic exchange couplings and reshapes the magnetic energy landscape, altering the relative stability of competing spin textures. Our approach does not rely on the explicit construction of microscopic probability distributions; instead, entropy is reconstructed from equilibrium finite-temperature simulations through standard thermodynamic relations, using the temperature dependence of the internal energy and related response functions such as the specific heat. Within this framework, entropy emerges as a collective thermodynamic observable that captures how the system explores its configuration space under thermal fluctuations.

Accordingly, the entropy reported here should not be interpreted as an intrinsic thermodynamic property of an isolated skyrmion configuration, but rather as an effective equilibrium quantity associated with the ensemble of strain-dependent magnetic textures. This distinction is essential in systems where multiple competing configurations---such as skyrmions, antiskyrmions, and umbrella-like states---coexist and fluctuate, and where the notion of a single well-defined microstate becomes physically irrelevant.

Beyond identifying phase boundaries, an important open question is whether equilibrium thermodynamic observables contain additional information about the microscopic reorganization of competing topological textures. In particular, it is not evident whether entropy simply follows the magnetic phase diagram or whether it provides independent insight into the configurational landscape associated with strain-driven chirality inversion. This question is especially relevant because thermodynamic measurements remain experimentally accessible even when direct imaging of magnetic textures is not feasible.

In this work, using a combination of spin-lattice dynamics and Monte Carlo simulations \cite{dosSantos2026,tranchida2018massively,thompson2022lammps}, we analyze how strain affects the internal energy, specific heat, and entropy across different magnetic phases of a chiral Kagome system. It should be emphasized that our primary objective here is not to provide an exhaustive critical analysis of the phase transitions themselves---a subject addressed in concurrent, dedicated studies---but rather to establish how bulk calorimetry can efficiently track these strain-induced topological crossovers. We show that strain induces pronounced entropy variations that serve as clear thermodynamic fingerprints of topological transitions, including the crossover between skyrmion and antiskyrmion regimes and the emergence of umbrella-like phases. Our results establish entropy as a central observable for characterizing strain-driven topological transitions in magnetic systems, providing a thermodynamic framework to study complex spin textures in regimes where microscopic descriptions in terms of individual configurations are neither practical nor physically meaningful. More generally, our goal is to determine which aspects of the strain-induced topological reorganization are encoded in bulk thermodynamic observables and which cannot be inferred directly from the magnetic phase diagram alone.


\section{MODEL AND METHODS}

\subsection{Magnetic Model and SLD Simulations}

\begin{figure}[ht]
\centering
\includegraphics[width=1.0\linewidth]{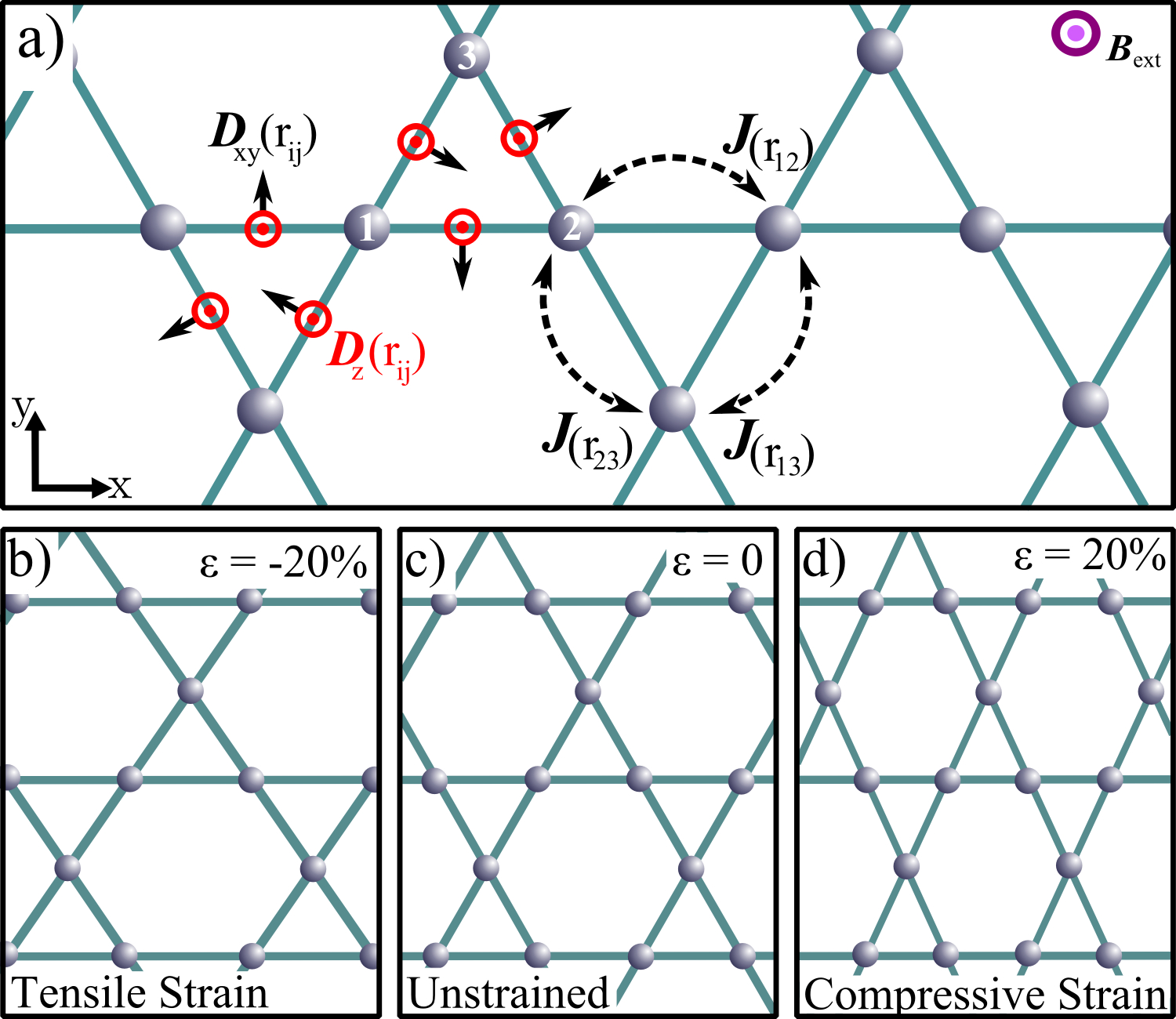}
\caption{(a) Kagome lattice and DM vectors. Labels $1,2,3$ represent the three sublattices. Bottom: schematics of the deformed Kagome lattice. The applied strain along the $x$ direction breaks the symmetry between sites (1, 2, 3), leading to anisotropic changes in bond lengths. In our simulations we have reached up to strains of $\pm  10\%$, nevertheless in (b) and (d) larger strains are included for visual purposes
}
\label{fig:Kagome_lattice}
\end{figure}

We consider a two-dimensional Kagome lattice, where each lattice site hosts an atom with a classical Heisenberg spin of unit length, ($|\Sv_i|=1$). The Kagome geometry can be described as a triangular Bravais lattice with a three-site basis, giving rise to three magnetic sublattices. In the absence of strain, all nearest-neighbor bonds are equivalent and have length ($r_0$), see Figure \ref{fig:Kagome_lattice}. 

The magnetic interactions are described by the Hamiltonian

\begin{eqnarray}
\mathcal{H}_{mag}&=&-\sum_{\langle ij\rangle}J(r_{ij})\;\Sv_i\cdot\Sv_j-\sum_{\langle ij\rangle}\Dv_{xy}(r_{ij})\cdot(\Sv_i\times\Sv_j)\nonumber\\
&&-\sum_{\langle ij\rangle}\Dv_{z}(r_{ij})\cdot(\Sv_i\times\Sv_j)-B\sum_i S^{z}_i,
\label{eq:HamSpin}
\end{eqnarray}

where $J(r_{ij})$ denotes the exchange interaction between spins separated by a distance $r_{ij}$, while $\Dv_{xy}(r_{ij})$ and $\Dv_{z}(r_{ij})$ represent an in-plane and an out-of-plane Dzyaloshinskii-Moriya interaction, respectively. The last term corresponds to the Zeeman interaction with an external magnetic field applied along the out-of-plane direction. This is a typical skyrmion model for $\Dv_{z}(r_{ij})=0$, whereas introducing an out-of-plane interaction may favour exotic phases, such as a chiral spin liquid.

\subsubsection{Strain-dependent interactions and Spin-Lattice Dynamics framework}

To introduce mechanical deformation, we employ the Spin-Lattice Dynamics framework developed in Ref.~\cite{dosSantos2026} leveraging the SPIN package of the software LAMMPS~\cite{tranchida2018massively,thompson2022lammps}. In this approach, the magnetic interactions become explicit functions of the interatomic distance, allowing the magnetic properties to respond to lattice distortions.

The exchange interaction is described through a Bethe-Slater form

\begin{eqnarray}
J(r_{ij})&=&4a\left(\frac{r_{ij}}{d}\right)^2\left[1-b\left(\frac{r_{ij}}{d}\right)^2\right]e^{-\left(\frac{r_{ij}}{d}\right)^2}\Theta\left(R_c-r_{ij}\right), \nonumber\\
\label{eq: J(r)}
\end{eqnarray}

where $a$, $b$, and $d$ are fitting parameters and $R_c$ is the interaction cutoff. The parameters were selected so that the relative variation of $J(r_{ij})$ with distance reproduces the behavior of the exchange interaction in bcc iron, as described in Ref.~\cite{dosSantos2026}.

A uniaxial strain $\epsilon$ is applied along the $x$-direction. As a consequence, the three nearest-neighbor bonds of the Kagome lattice become inequivalent (see Fig. \ref{fig:Kagome_lattice}), generating anisotropic exchange couplings. This strain-induced anisotropy modifies the balance between exchange and Dzyaloshinskii-Moriya interactions and stabilizes a rich variety of magnetic textures, including skyrmion lattices, skyrmion fluids, antiskyrmion phases, and umbrella-like magnetic states as strain is varied. A detailed characterization of the strain-temperature phase diagram and the associated reciprocal-space signatures can be found in Ref.~\cite{dosSantos2026}. Figure \ref{fig:phase_diagram} reproduces a representative strain-temperature phase diagram, including snapshots of the different magnetic phases, which will be used throughout this work as a structural reference for interpreting the thermodynamic observables.

Within the spin-lattice dynamics formalism, the coupled spin and lattice degrees of freedom are governed by stochastic Langevin equations~\cite{tranchida2018massively,thompson2022lammps}. 

\begin{equation}
\frac{d\bf{r}_i}{dt} = \frac{\bf{p}_i}{m_i} \label{EOM-p1}    
\end{equation}
\begin{equation}
   \frac{d\bf{p}_i}{dt} = \sum_{i,j,i\neq j}^{N} \left[-\frac{dV \left(r_{ij}\right)}{dr_{ij}} + \frac{dJ\left(r_{ij}\right)}{dr_{ij}} \bf{S}_i \cdot \bf{S}_j  \right]\bf{e}_{ij} - \frac{\gamma_L}{m_i} \bf{p}_i + \bf{\xi}_i  \label{eq:EOM-atoms} 
\end{equation}
\begin{equation}
    \frac{d\Sv_i}{dt} = \frac{1}{1+\lambda_s^2} \left[ \left( \bf{\omega_i} + \bf{\zeta}_i \right) \times \Sv_i + \lambda_s\Sv_i \times \left(\bf{\omega}_i \times \Sv_i\right)  \right]  \label{EOM-spins}
\end{equation}

The spins temporal evolution is modeled through the stochastic Landau-Lifshitz-Gilbert (sLLG) equation (eq.~\ref{EOM-spins}), where the effective field acting on spin $i$ is expressed as $\omega_i = - \frac{1}{\hbar} \frac{\partial \mathcal{H}_{\text{mag}}}{\partial \Sv_i}$. The parameter $\lambda_s$ corresponds to the Gilbert damping for spins, and $\zeta(t)$ represents a stochastic field following a Gaussian probability distribution. The dynamics of the atoms, which are influenced by both spins orientation and the properties of the exchange function $ J(r_{ij})$, is described by Equation (\ref{eq:EOM-atoms}). The parameter $\gamma_L$ represents the lattice damping coefficient, while $\xi(t)$ denotes a random fluctuating force sampled from a Gaussian distribution. However, in the present work we employ a frozen-lattice approximation. After the prescribed strain is imposed, atomic positions are kept fixed and only the spin degrees of freedom evolve dynamically. This approximation is justified because the objective of the present study is to investigate the thermodynamic response of the magnetic subsystem while retaining the strain-induced modification of the magnetic interactions.

\subsubsection{Simulation details}

Simulations were performed on a Kagome lattice containing $N=6912$ spins arranged in a $48\times48$ supercell with periodic boundary conditions in both in-plane directions. The nearest-neighbor distance of the undeformed lattice was set to $r_0=0.5$ Å.

All energies and temperatures are expressed in units of the nearest-neighbor exchange interaction of the undeformed lattice, $J_0=19.43$ meV. The magnetic parameters were fixed to $D_{xy}/J_0=0.5$, $D_z/J_0=\sqrt{3}$ and $B/J_0=0.09$, while all magnetic interactions were restricted to nearest neighbors. In the strain-free case, previous works \cite{RosalesSkyrmionFluid2023,AlbarracinSpinLiquids2024} have shown that this particular set of parameters has a rich phenomenology with temperature. As the temperature is lowered, the system goes from a paramagnetic phase to a chiral spin liquid phase, which serves as a background as a skyrmion fluid emerges upon cooling.

The strain was varied in the interval $-10\%\leq\epsilon\leq 10\%$, covering both tensile and compressive deformations. Spin-lattice dynamics simulations employed a timestep of 1 fs and were typically run for $10^6$ integration steps, which was sufficient to reach stationary values of the magnetic observables. The Gilbert damping parameter was fixed to $\lambda_s=0.01$. Complementary Monte Carlo Metropolis simulations, following the annealing protocol described in Ref.~\cite{dosSantos2026}, were also performed to verify the consistency of the thermodynamic observables obtained here from the spin-lattice simulations.

\subsection{Thermodynamic Framework}

Rather than relying on an explicit microscopic construction of the partition function, we determine the thermodynamic observables directly from equilibrium simulations. For each value of temperature $T$ and strain $\epsilon$, we compute the internal energy of the full interacting spin system as
\begin{equation}
U(T,\epsilon)=\langle \mathcal H\rangle,
\label{eq:U}
\end{equation}
where $\langle \cdots \rangle$ denotes the thermal average over equilibrium configurations. Simulations are performed for finite-size lattices with periodic boundary conditions, sampling equilibrium configurations within the canonical ensemble at fixed temperature and strain.

The corresponding specific heat is obtained as
\begin{equation}
C(T,\epsilon)=\frac{\partial U(T,\epsilon)}{\partial T}=\frac{1}{k_B T^2}
\left(
\langle \mathcal H^2\rangle - \langle \mathcal H\rangle^2
\right).
\label{eq:C}
\end{equation}
 
Thermal averages were computed over 2000 independent equilibrium configurations per $(T,\epsilon)$ point.
In practice, direct numerical differentiation of $U$ strongly amplifies statistical noise. For each fixed strain we therefore fit $U(T,\epsilon)$ with a sixth-order polynomial in temperature and obtain $C(T,\epsilon)$ by differentiating the fit analytically.
Since our simulations provide access to equilibrium averages but not to the absolute entropy constant, we reconstruct the entropy change from the standard thermodynamic relation
\begin{equation}
\Delta S(T,\epsilon)=
\int_{T_{\rm ref}}^{T}\frac{C(T',\epsilon)}{T'}\,dT' .
\label{eq:DS}
\end{equation}
The reference temperature is taken as the lowest simulated temperature, $T_{\rm ref}=0.0602$, which lies sufficiently deep in the ordered phase for the entropy variations below it to be negligible within the numerical resolution.
Accordingly, the quantity reported throughout this work corresponds to the entropy variation relative to a chosen reference temperature $T_{\rm ref}$. When $T_{\rm ref}$ is taken deep in a highly ordered low-temperature regime, we fix the additive constant by setting $S(T_{\rm ref},\epsilon)=0$. This choice merely sets the zero of the entropy scale, common to all strain values, and should not be read as an estimate of the absolute entropy of an isolated magnetic texture. All thermodynamic quantities are understood as collective observables of the full interacting spin system and are reported in normalized form, corresponding to intensive quantities per spin.

\begin{figure}[t]
\centering
\includegraphics[width=\linewidth]{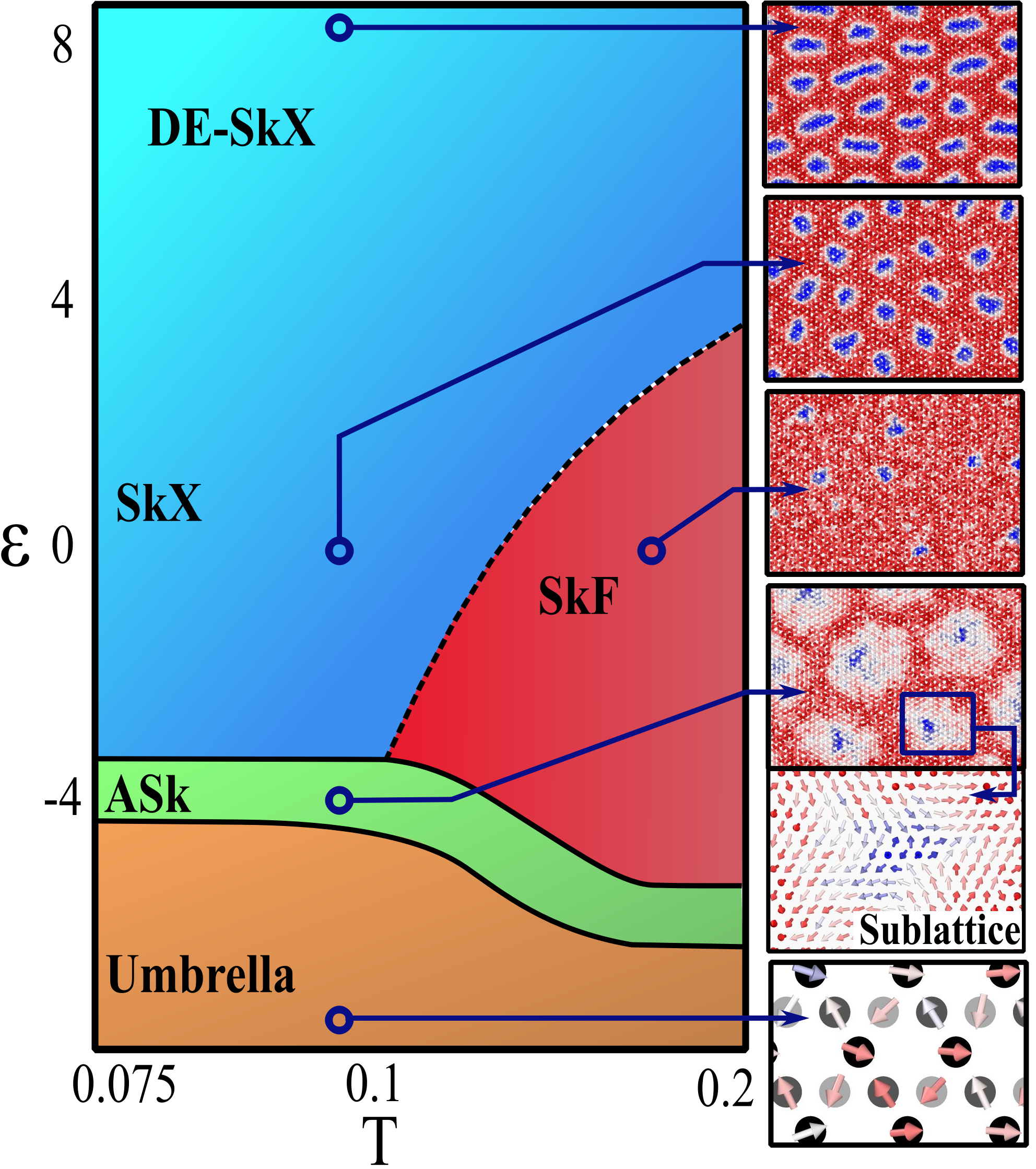}
\caption{
Strain--temperature phase diagram of the chiral Kagome spin system.
The diagram summarizes the evolution of magnetic textures as a function of temperature and strain, including the skyrmion crystal (SkX), the diluted elongated skyrmion crystal (DE-SkX), the skyrmion fluid (SkF), the antiskyrmion (ASk) regime, and the umbrella-like regime. Representative configurations are shown for selected points in the phase diagram. In the case of the ASk region, a zoom-in is shown for a single sublattice. 
}
\label{fig:phase_diagram}
\end{figure}

The strain--temperature phase diagram shown in Fig.~\ref{fig:phase_diagram} provides the structural backbone for our thermodynamic analysis. Each point in the diagram corresponds to an equilibrium configuration obtained from spin-lattice and Monte Carlo simulations, where spin textures are characterized. The system exhibits a sequence of distinct magnetic regimes as a function of strain and temperature. Without strain, the system transitions smoothly from skyrmion lattices (SkX) to fluids (SkF) as the temperature increases. Applying a compressive strain leads to an stabilization of the skyrmion lattice and the elongation of the textures, originating a diluted elongated skyrmion lattice (DE-SkL). Applying a tensile strain, antiskyrmion phases (AsK), and umbrella-like configurations emerge. These regimes are identified through characteristic signatures in the structure factor, such as ring-like patterns, multi- peaks, and symmetry-selective intensity distributions across the Brillouin zone~\cite{dosSantos2026}.

In the present work, we use this phase diagram as a reference to analyze the thermodynamic response of the system. For each point $(T,\epsilon)$, the internal energy is obtained from equilibrium simulations, from which the specific heat and entropy variation are reconstructed as described above. This establishes a direct correspondence between thermodynamic observables and the underlying topological and structural transitions encoded in the phase diagram. This strategy enables us to identify clear thermodynamic fingerprints of topological transitions across the strain--temperature phase diagram.


\section{Thermodynamic results}

\subsection{Entropy landscape across the strain--temperature diagram}

\begin{figure}[t]
\centering
\includegraphics[width=0.9\linewidth]{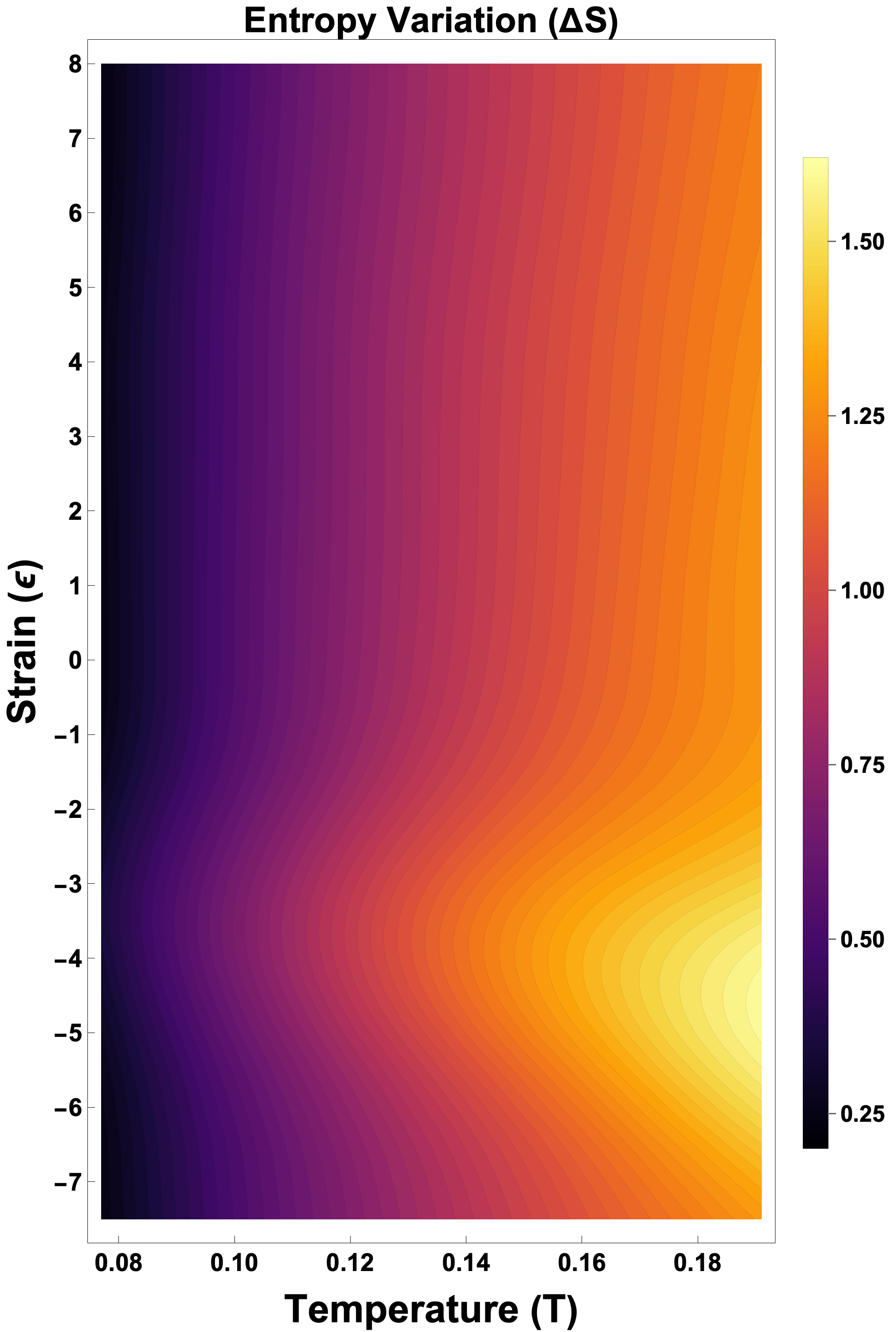}
\caption{
Entropy variation in the strain--temperature plane. The map reveals a smooth overall increase with temperature together with a localized enhancement under tensile strain, centered near the region where the structural phase diagram indicates the crossover from skyrmion-dominated textures to antiskyrmion and umbrella-like regimes.
}
\label{fig:entropy_map}
\end{figure}

We begin by analyzing the entropy variation across the strain--temperature plane, since entropy provides the most direct thermodynamic measure of how the ensemble of magnetic textures reorganizes under thermal fluctuations and mechanical deformation. Figure~\ref{fig:entropy_map} shows the reconstructed entropy as a function of temperature and strain.

A first general feature is the monotonic increase of entropy with temperature over the whole diagram, as expected from the progressive thermal activation of additional magnetic configurations. Beyond this overall trend, the entropy map displays a pronounced strain dependence. At fixed temperature, the entropy does not grow monotonically toward tensile strain. Instead, it develops a localized maximum whose position shifts from $\epsilon \simeq -3.5\%$ at the lowest temperatures to $\epsilon \simeq -4.5\%$ at the highest ones. Deeper in the tensile sector, within the umbrella-like regime, the entropy decreases again, and at $\epsilon=-7.5\%$ it returns to values close to those of the unstrained system. The enhancement is largest at intermediate-to-high temperatures, where the maximum exceeds the unstrained value by about $0.3$. This behavior indicates that strain does not merely shift the energy scale of the system, but substantially reshapes the accessible configurational manifold.

This enhancement is not uniform in the phase diagram. When compared with the strain--temperature structural map in Fig.~\ref{fig:phase_diagram}, the largest entropic response is found close to the region where the skyrmion-dominated regime gives way to antiskyrmion and umbrella-like textures. In the reference phase diagram, this range of tensile strain is associated with a marked reorganization of both real-space textures and reciprocal-space signatures, including the appearance of antiskyrmion configurations and the eventual stabilization of the single-$\mathbf q$ umbrella-like phase~\cite{dosSantos2026}. The entropy therefore provides a thermodynamic signature of the same competition between topologically distinct states encoded in the structural phase diagram.

From this perspective, the entropy map reveals that the tensile-strain sector is thermodynamically more active than the compressive one. While compressive strain mainly preserves the skyrmionic character of the system and produces comparatively smoother entropy variations, tensile strain promotes a much broader redistribution of statistical weight among competing textures. This suggests that the crossover toward antiskyrmion and umbrella-like regimes is accompanied by an enlarged effective phase space, which manifests as an entropic enhancement.

These results indicate that entropy is not a featureless background quantity but a sensitive thermodynamic collective observable that tracks the reorganization of the magnetic ensemble. In this sense, the entropy landscape already anticipates the topological transitions encoded in the strain--temperature diagram and provides the first clear thermodynamic fingerprint of the competition between skyrmion, antiskyrmion, and umbrella-like states. To identify the origin of these entropic features more sharply, we next examine the corresponding specific-heat response.

\subsection{Specific-heat fingerprints of strain-driven transitions}

To resolve the entropy features identified above, we examine the specific heat across the strain--temperature plane. As a response function, the specific heat provides a sharper probe of thermodynamic activity, allowing us to identify regions where the system undergoes rapid configurational rearrangements, consistent with the entropy enhancement discussed above.

\begin{figure}[t]
\centering
\includegraphics[width=0.9\linewidth]{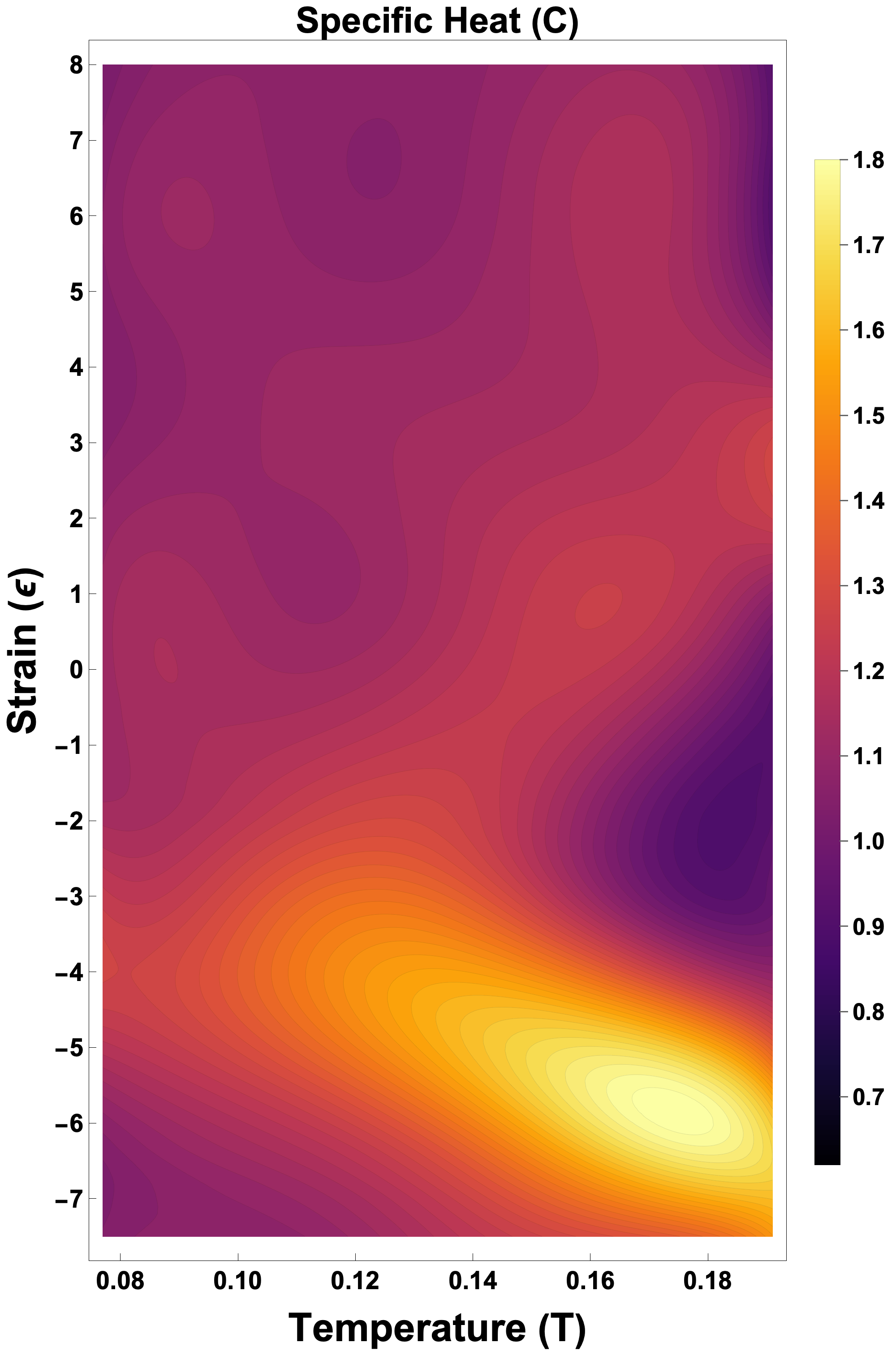}
\caption{
Specific heat in the strain--temperature plane. A single ridge appears in the tensile-strain regime and follows the antiskyrmion band of the phase diagram in Fig.~\ref{fig:phase_diagram}, signaling enhanced thermodynamic response associated with the crossover between skyrmion, antiskyrmion, and umbrella-like configurations.
}
\label{fig:specific_heat_map}
\end{figure}

Figure~\ref{fig:specific_heat_map} shows the specific heat as a function of temperature and strain. In contrast to the smooth entropy landscape, the specific heat exhibits a single, well-defined ridge of enhanced thermal response.

This ridge lies in the tensile-strain regime and runs diagonally across the map, from $\epsilon \simeq -4\%$ at $T\simeq 0.08$ to $\epsilon \simeq -6\%$ at $T\simeq 0.18$, while its height increases from $C\simeq 1.3$ to $C\simeq 1.8$ over the same range. Its center closely follows the antiskyrmion band of the phase diagram in Fig.~\ref{fig:phase_diagram}: at each temperature, the maximum of $C$ lies within about $0.2\%$ in strain of the center of the ASk region. The ridge is broader than the ASk band itself, with a width of about $2.5$--$3\%$ in strain, so it should be read as a marker of where the antiskyrmion regime sits rather than as a sharp phase boundary.

From a thermodynamic perspective, these enhanced regions correspond to maxima in $\partial U/\partial T$, signaling strong fluctuations in the energy landscape. This behavior is characteristic of competing states with comparable energies, where small thermal variations lead to significant reweighting of configurations.

The ridge also coincides with the region where the entropy varies most rapidly with strain, particularly for $T\gtrsim 0.16$, while at lower temperatures the two features are offset by about $1\%$. Since $\Delta S$ is reconstructed from $C$, this coincidence alone is not an independent test. That test is provided by the phase diagram of Ref.~\cite{dosSantos2026}, obtained from separate Monte Carlo simulations and structure-factor analysis. The fact that the specific-heat ridge follows the antiskyrmion band identified there shows that the thermodynamic response is tied to the underlying topological reorganization, and that the specific heat provides a direct fingerprint of the transitions encoded in the strain--temperature diagram.

Overall, the entropy map identifies where configurational activity is enhanced, while the specific heat locates the antiskyrmion regime within the strain--temperature plane.

\subsection{Thermoelastic response and entropic renormalization of stiffness}
To further characterize the coupling between mechanical deformation and thermodynamic behavior, we analyze the strain-dependent curvature of the free energy. Rather than computing the second derivative of the free energy directly, we evaluate it through its energetic and entropic contributions as
\begin{equation}
\kappa_{\mathrm{eff}}(\epsilon,T)
=
\frac{1}{A_0}
\left(
\frac{\partial^2 U(\epsilon,T)}{\partial \epsilon^2}
-
T\,\frac{\partial^2 \Delta S(\epsilon,T)}{\partial \epsilon^2}
\right).
\label{eq:kappa_eff}
\end{equation}
where $A_0$ is the reference area of the undeformed Kagome lattice. This expression follows from the thermodynamic relation $F=U-TS$ and makes explicit the competition between energetic and entropic contributions to the effective stiffness.

The first term represents the intrinsic energetic cost of deformation, while the second term accounts for the entropic contribution, which becomes increasingly relevant as temperature increases. The quantity $\kappa_{\mathrm{eff}}(\epsilon,T)$ therefore measures the local curvature of the free-energy landscape around a given strain value and provides a direct probe of the thermoelastic response of the magnetic system.

\begin{figure}[t]
\centering
\includegraphics[width=1.0\linewidth]{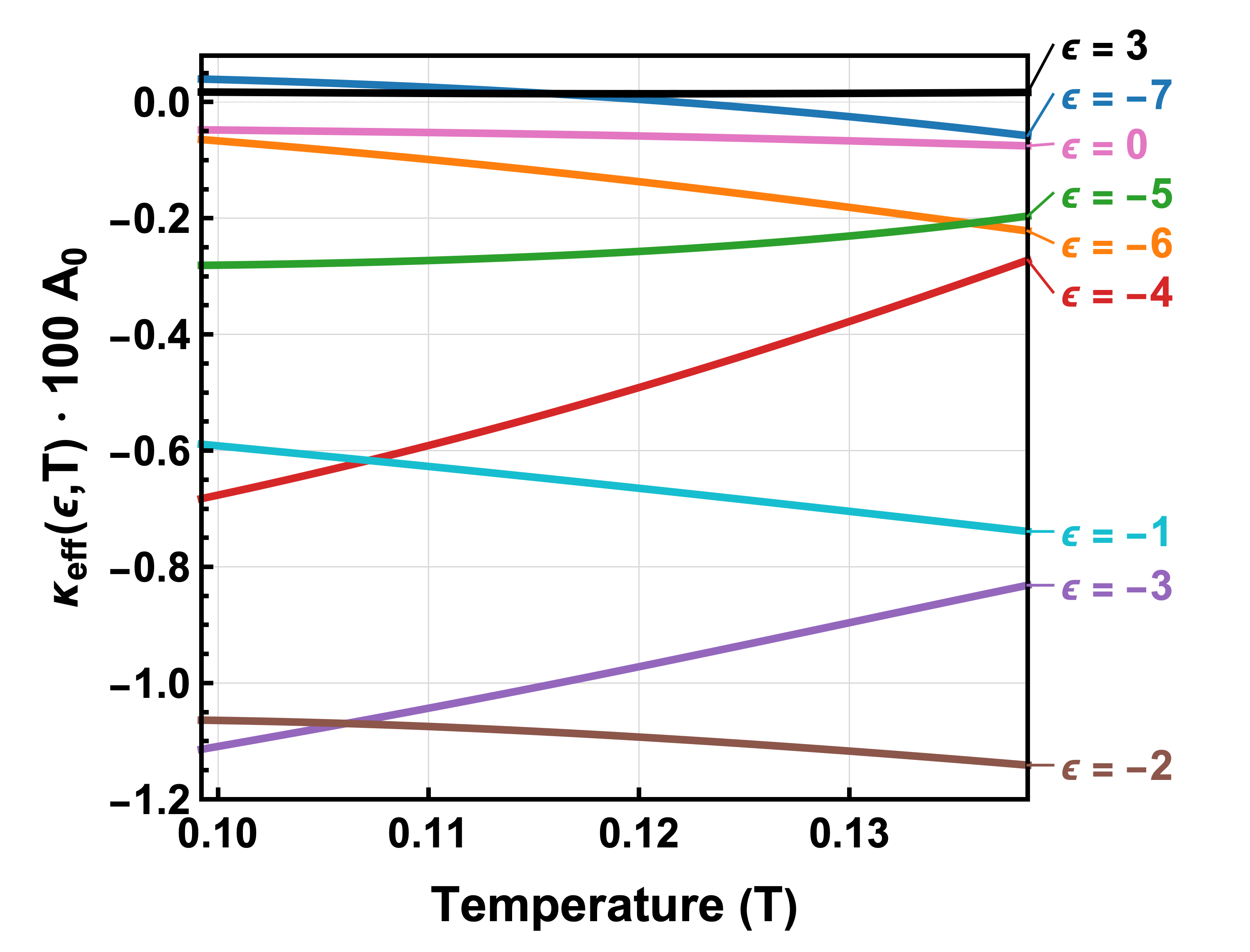}
\caption{
Temperature dependence of the amplified effective modulus $100A_0 \cdot \kappa_{\mathrm{eff}}(\epsilon,T) $ for different fixed strain values $\epsilon$. The smooth temperature behavior contrasts with the localized ridge observed in the specific heat, while crossings between curves reveal a thermally driven reorganization of relative stiffness across different strain sectors.
}
\label{fig:kappa}
\end{figure}

Figure~\ref{fig:kappa} shows $100A_0\,\kappa_{\mathrm{eff}}(\epsilon,T)$ as a function of temperature for several fixed strain values. A first notable feature is the smooth, nearly linear temperature dependence of all curves, indicating that the thermoelastic response does not exhibit sharp singularities, in contrast to the behavior observed in the specific heat. Instead, the effective stiffness evolves gradually across the strain--temperature plane.

We note that $\kappa_{\mathrm{eff}}(\epsilon,T)$ is negative over most of the explored range, with only small positive values for $\epsilon=3$ and for $\epsilon=-7$ at the lowest temperatures shown. A negative value does not imply a genuine mechanical instability of the lattice: within the frozen-lattice approximation employed here, atomic positions are held fixed at each prescribed strain, so the system cannot relax toward a lower-energy configuration even if $\kappa_{\mathrm{eff}}<0$. Instead, the sign and magnitude of $\kappa_{\mathrm{eff}}$ should be understood as characterizing the curvature of the magnetic contribution to the free energy at fixed strain, superimposed on, but not replacing, the elastic energy cost of the underlying lattice deformation, which is not included in $\mathcal{H}_{mag}$.

The second derivatives entering Eq.~(\ref{eq:kappa_eff}) were evaluated from cubic interpolants of the fitted $U(T,\epsilon)$ and $\Delta S(T,\epsilon)$ over the sampled strain grid, with a spacing $\Delta\epsilon \simeq 0.22\%$. Since both quantities derive from the sixth-order polynomial fits in temperature described above, the curves shown in Fig.~\ref{fig:kappa} represent the smooth underlying trend rather than point-to-point numerical fluctuations.

Despite this smooth behavior, the relative ordering of the curves changes with temperature, leading to multiple crossings between different strain sectors. This demonstrates that the stiffness hierarchy among distinct strain configurations is thermally reorganized. The relative weight of the two contributions depends on strain. For $\epsilon=-4$, $-3$ and $-2$, the energetic term dominates at the lowest temperatures shown, and the entropic term grows steadily with temperature, reaching between roughly $55\%$ and $85\%$ of the energetic one at the upper end of the window. For $\epsilon=-6$, $-1$ and $0$, in contrast, the entropic contribution is already comparable to or larger than the energetic one at $T\simeq 0.10$.

From a thermodynamic perspective, this behavior reflects the competition between the energetic term $\partial^2 U/\partial \epsilon^2$ and the entropic contribution $-T\,\partial^2 S/\partial \epsilon^2$. The latter introduces a temperature-dependent renormalization of the effective stiffness, which can even dominate the response in certain regions of the diagram. As a result, the effective modulus is not a purely mechanical property, but a thermodynamic observable that encodes the interplay between deformation and configurational entropy.

Importantly, the absence of sharp features in $\kappa_{\mathrm{eff}}(\epsilon,T)$ indicates that the strain-driven transitions identified in the entropy and specific-heat maps do not correspond to abrupt mechanical instabilities. Instead, they manifest as a continuous reorganization of the free-energy curvature, consistent with a gradual competition between different magnetic textures across the strain--temperature phase diagram.

These results show that the thermoelastic response provides complementary information to entropy and specific heat, revealing how the balance between energetic and entropic contributions governs the system's local stability under deformation.

\section{Conclusions}

We have thermodynamically analyzed a strain-controlled chiral kagome system, establishing a direct correspondence between macroscopic observables and the strain-driven reorganization of skyrmion, antiskyrmion, and umbrella-like textures. Entropy provides a global signature of this process, exhibiting a localized enhancement under tensile strain, peaked between $\epsilon \simeq -3.5\%$ and $-4.5\%$, that captures the growth of the accessible configurational manifold during topological crossovers. The specific heat sharpens this picture with a single ridge of enhanced response whose center follows the antiskyrmion band of the phase diagram, indicating that the entropic gain is driven by strong configurational reweighting rather than trivial heating.

Furthermore, the free-energy curvature reveals that the effective modulus $\kappa_{\mathrm{eff}}(\epsilon,T)$ is strongly renormalized by entropy. Its thermal evolution exhibits multiple crossings between strain sectors, demonstrating that mechanical stiffness in these systems is fundamentally a thermodynamic observable governed by the competition between energetic and entropic contributions.

Ultimately, strain actively reshapes the system's thermodynamic landscape. Entropy, specific heat, and thermoelastic stiffness act as complementary fingerprints: capturing broad configurational activity, locating the antiskyrmion regime, and probing the free-energy curvature, respectively. This establishes a robust thermodynamic framework for characterizing strain-driven topological transformations and highlights the integral role of thermoelastic effects in the finite-temperature behavior of skyrmion-hosting materials.

\begin{acknowledgments} 
 Authors acknowledge partial support from CEDENNA Grant 250002, Fondecyt Grant (Chile) under contracts 1240582 and 1250173.
B.C.and M.H.G. acknowledges support from Pontificia Universidad Católica de Valparaíso (PUCV) and the Dirección de Postgrado of Universidad Técnica Federico Santa María (UTFSM). 
B.C. further acknowledges support from the Programa de Incentivo a la Iniciaci\'on Cient\'ifica (PIIC) No.~005/2026 and ANID Becas/Doctorado Nacional 21250015. This work used the TOKO Cluster from FCEN-UNCuyo and computational resources from UNC Superc c\'omputo (CCAD), which are part of the SNCAD-MinCyT, Argentina. H.D.R. and F.A.G.A. are partially supported by CONICET (PIP 2021-112200200101480CO),  SECyT UNLP PI+D  X947 and X1065, and PICT-2020 - SERIEA-03205.
\end{acknowledgments}

\appendix
 
\bibliography{references}

\end{document}